\documentclass[aps,prab,reprint]{revtex4-2}

\pdfoutput=1

\usepackage{amsmath,amssymb}
\usepackage{graphicx}
\usepackage{bm}
\usepackage[caption=false,labelformat=simple]{subfig}

\usepackage{hyperref}

\newcommand{\lr}[1]{\!\left(#1\right)}
\newcommand{\lrany}[3]{\!\left#1#2\right#3}
\newcommand{\m}{\mathrm{m}}
\newcommand{\rad}{\mathrm{rad}}
\newcommand{\um}{\mathrm{\mu m}}
\newcommand{\GeV}{\mathrm{GeV}}

\begin{document}

\title{On the Interpretation of Measured Dispersion\texorpdfstring{\\}{ }for Emittance Preservation in a Beam Transport Line}

\author{Takashi~Mori}
\email{takashi.mori@kek.jp}
\affiliation{%
High Energy Accelerator Research Organization (KEK),\\
Tsukuba, Ibaraki 305-0801, Japan
}

\date{\today}

\begin{abstract}
  Motivated by the goal of resolving a long-standing emittance blowup that has persisted for nearly a decade in the SuperKEKB beam transport lines,
  we reexamine the interpretation of energy-modulation-based dispersion measurements.
  In general, measured dispersion cannot be separated into static lattice dispersion and beam-state-dependent effects from a dispersion measurement alone.
  Modeling shot-to-shot orbit, trajectory-angle, and centroid-energy jitter, we express the measured dispersion as
  $\eta_{\mathrm{meas}} = \eta_{\mathrm{lat}} + \eta_{\mathrm{eff}}$,
  where $\eta_{\mathrm{lat}}$ is the lattice dispersion and $\eta_{\mathrm{eff}}$ is an effective dispersion arising from orbit-energy jitter correlations.
  Minimizing $\eta_{\mathrm{meas}}$ can therefore leave a residual lattice dispersion ($\eta_{\mathrm{lat}} \simeq -\eta_{\mathrm{eff}}$)
  that enlarges the downstream projected emittance in both multi-wire and quadrupole-scan measurements.
  To distinguish dispersive effects from other beam-state changes, we introduce a dispersion-invariant extended emittance $\varepsilon_D = \sqrt{\det(\Sigma_D)}$ from the jitter covariance matrix
  $\Sigma_D$ and evaluate it alongside a dispersion-based indicator and the transverse correlation norm $\|\rho_{xy}\|_{\mathrm{F}}$.
  Applied to the SuperKEKB positron and electron transport lines, this analysis shows that vertical emittance growth can persist despite a small $\eta_{\mathrm{meas}}$-based vertical indicator,
  while combining $\|\rho_{xy}\|_{\mathrm{F}}$ and $\varepsilon_D$ separates dispersion-mediated coupling from non-dispersive jitter evolution and instrumental effects such as beam position monitor response imbalance.
\end{abstract}

\maketitle

\section{Introduction}
\label{sec:introduction}

Preserving beam emittance along beam transport lines is essential for
high-luminosity colliders and linac-based light sources.
In such lines, dispersion measurements---most commonly performed via energy
modulation~\cite{Minty_2003}---are routinely used to characterize dispersive effects and guide
optics correction.
In practice, however, emittance growth and apparent transverse phase-space
correlations do not always originate solely from static lattice imperfections
or intrinsic betatron coupling; they can also arise from correlations within
shot-to-shot beam jitter ensembles, instrumental response imperfections, and the
way dispersion is defined and corrected.

In single-pass linear accelerators and beam transport lines, dispersion matching, dispersion-free steering, and optics tuning are standard methods
for preserving projected emittance~\cite{Raubenheimer_1991,Minty_2003,Latina_2014,Prat_2014}.
Passive monitoring of dispersion and coherent jitter from natural pulse-to-pulse beam fluctuations---including correlation-based dispersion monitoring~\cite{Emma_1990,Pfingstner_2017}
and singular-value-decomposition (SVD)-based model-independent analysis~\cite{Irwin_1999}---has also been widely applied to single-pass beamlines,
while trajectory-based optics studies have emphasized the sensitivity of one-pass diagnostics to beam position monitor (BPM) gain and calibration errors~\cite{Zhang_2018}.
In single-pass transport lines, however, neither passive dispersion estimation nor global jitter mode decomposition alone directly resolves the fundamental ambiguity
between static lattice dispersion and upstream beam-state orbit--energy correlations when diagnosing emittance blowup.

A central point of this paper is that measured dispersion in a beam transport line cannot in general be separated into static lattice dispersion and
beam-state-dependent contributions from a dispersion measurement alone.
Starting from the covariance structure of shot-to-shot orbit, trajectory-angle, and centroid-energy jitter, we express the measured dispersion as
$\eta_{\mathrm{meas}} = \eta_{\mathrm{lat}} + \eta_{\mathrm{eff}}$,
where $\eta_{\mathrm{lat}}$ denotes the lattice dispersion and $\eta_{\mathrm{eff}}$ is an effective dispersion arising from orbit-energy jitter correlations.
Because conventional dispersion correction minimizes $\eta_{\mathrm{meas}}$ rather than $\eta_{\mathrm{lat}}$ directly,
this ambiguity can leave a finite residual lattice dispersion ($\eta_{\mathrm{lat}} \simeq -\eta_{\mathrm{eff}}$) that degrades the projected emittance downstream.
To separate dispersion-mediated effects from other changes in the jitter distribution,
we introduce an extended emittance $\varepsilon_{D}$ that is invariant under both linear dispersion mixing and uncoupled linear transport,
and evaluate it jointly with a dispersion-based indicator and the transverse correlation norm $\|\rho_{xy}\|_{\mathrm{F}}$.

This study is motivated by the nearly decade-long, unresolved emittance blowup in the SuperKEKB positron and electron beam transport lines (BTp and BTe),
where controlling the jitter-inclusive projected emittance is directly tied to main-ring injection efficiency.
To illustrate and test our framework in an operational beamline environment, we analyze archived BPM and emittance measurement data from BTp and BTe.
Details of the SuperKEKB beam transport lattice and optics design are documented elsewhere~\cite{bib:SuperKEKB, Funakoshi_2024}; here we keep the lattice description concise
and focus on the physical interpretation of the measured diagnostics along the beamlines.

The remainder of this paper is organized as follows.
Section~\ref{sec:theory} presents the theoretical framework for effective dispersion, residual-dispersion effects on projected emittance,
the dispersion- and transport-invariant extended emittance $\varepsilon_{D}$, and the transverse correlation norm $\|\rho_{xy}\|_{\mathrm{F}}$.
Section~\ref{sec:observations} applies this framework to BTp and BTe observations of dispersion-based indicators, transverse correlation norms,
extended emittance, and jitter-inclusive projected emittances.
Section~\ref{sec:discussion} discusses implications for beamline tuning, instrumental mechanisms such as BPM response imbalance, and emittance-preservation diagnostics.
Finally, Section~\ref{sec:conclusion} summarizes our conclusions.

\section{Theoretical Framework}
\label{sec:theory}

We consider linear single-plane transverse motion ($x$ or $y$) along a beam
transport line in the ultrarelativistic limit ($v \to c$),
where the relative momentum deviation $\delta = \Delta p/p_0$ coincides with
the relative energy deviation $\Delta E/E_0$.

\subsection{Beam-Jitter State Vector}
At a given longitudinal position $s$, let $\Delta_\beta$ and $\Delta'_\beta$
denote the shot-to-shot transverse orbit and trajectory-angle jitter of the
bunch centroid in the absence of local lattice dispersion, and let
$\delta_{\mathrm{c}}$ denote the shot-to-shot centroid energy jitter.
All jitter variables are defined as zero-mean fluctuations about the reference
trajectory ($\langle \Delta_\beta \rangle = \langle \Delta'_\beta \rangle =
\langle \delta_{\mathrm{c}} \rangle = 0$).
In the presence of a local lattice dispersion $\eta_{\mathrm{lat}}$ and its
longitudinal derivative $\eta'_{\mathrm{lat}}$, the observed centroid orbit and
trajectory-angle jitter are given by
\begin{equation}
  \Delta = \Delta_\beta + \eta_{\mathrm{lat}}\delta_{\mathrm{c}},
  \qquad
  \Delta' = \Delta'_\beta + \eta'_{\mathrm{lat}}\delta_{\mathrm{c}}.
  \label{eq:jitter_decomp}
\end{equation}
We represent the non-dispersive and observed jitter states by the
three-dimensional state vectors
\begin{equation}
  D_\beta =
  \begin{pmatrix}
    \Delta_\beta\\
    \Delta'_\beta\\
    \delta_{\mathrm{c}}
  \end{pmatrix},
  \qquad
  D =
  \begin{pmatrix}
    \Delta\\
    \Delta'\\
    \delta_{\mathrm{c}}
  \end{pmatrix}.
  \label{eq:D_state}
\end{equation}
The covariance matrix of the observed jitter state is defined in block-matrix
form as
\begin{align}
  \Sigma_D
  &=
  \langle D D^{\top} \rangle
  \nonumber \\
  &=
  \begin{pmatrix}
    \Sigma_{\Delta}                            & \Sigma_{\Delta \delta_{\mathrm{c}}} \\
    \Sigma_{\Delta \delta_{\mathrm{c}}}^{\top} & \sigma_{\delta_{\mathrm{c}}}^2
  \end{pmatrix},
  \label{eq:Sigma_D}
\end{align}
with the transverse orbit-jitter covariance block
\begin{equation}
  \Sigma_\Delta =
  \begin{pmatrix}
    \langle\Delta^2\rangle      & \langle\Delta\Delta'\rangle\\
    \langle\Delta\Delta'\rangle & \langle{\Delta'}^2\rangle
  \end{pmatrix},
  \label{eq:Sigma_Delta}
\end{equation}
and the analogous non-dispersive covariance matrix $\Sigma_{D_\beta} = \langle
D_\beta D_\beta^{\top} \rangle$ with blocks $\Sigma_{\Delta_\beta}$ and
$\Sigma_{\Delta_\beta \delta_{\mathrm{c}}}$.

\subsection{Orbit-Energy Covariance}
Even where the local lattice dispersion vanishes, upstream optics, cavity
kicks, or correlated injector fluctuations can induce a nonzero non-dispersive
orbit-energy covariance vector,
\begin{equation}
  \Sigma_{\Delta_\beta \delta_{\mathrm{c}}} =
  \begin{pmatrix}
    \langle\Delta_\beta\delta_{\mathrm{c}}\rangle\\
    \langle\Delta'_\beta\delta_{\mathrm{c}}\rangle
  \end{pmatrix}.
  \label{eq:Sigma_Delta_delta_beta}
\end{equation}
To express this covariance in units of dispersion (assuming
$\sigma_{\delta_{\mathrm{c}}}^2 = \langle\delta_{\mathrm{c}}^2\rangle > 0$),
we introduce the effective-dispersion vector
\begin{equation}
  \begin{pmatrix}
    \eta_{\mathrm{eff}}\\
    \eta'_{\mathrm{eff}}
  \end{pmatrix}
  \equiv
  \frac{\Sigma_{\Delta_\beta \delta_{\mathrm{c}}}}{\sigma_{\delta_{\mathrm{c}}}^2}.
  \label{eq:eta_eff}
\end{equation}
The quantity $\eta_{\mathrm{eff}}$ (and $\eta'_{\mathrm{eff}}$) is not a
lattice function; it is a beam-state-dependent quantity characterizing the
linear orbit-energy correlation of a given jitter ensemble.

From Eq.~\eqref{eq:jitter_decomp}, the observed orbit-energy covariance vector
in Eq.~\eqref{eq:Sigma_D} takes the form
\begin{equation}
  \Sigma_{\Delta\delta_{\mathrm{c}}} =
  \begin{pmatrix}
    \langle\Delta\delta_{\mathrm{c}}\rangle\\
    \langle\Delta'\delta_{\mathrm{c}}\rangle
  \end{pmatrix}
  =
  \Sigma_{\Delta_\beta\delta_{\mathrm{c}}}
  +
  \begin{pmatrix}
    \eta_{\mathrm{lat}}\\
    \eta'_{\mathrm{lat}}
  \end{pmatrix}
  \sigma_{\delta_{\mathrm{c}}}^2.
  \label{eq:Sigma_Delta_delta}
\end{equation}

\subsection{Dispersion Correction Ambiguity}
\label{ssec:dispersion_correction}

Dividing Eq.~\eqref{eq:Sigma_Delta_delta} by $\sigma_{\delta_{\mathrm{c}}}^2$
gives the measured dispersion inferred from the linear orbit-energy response,
\begin{equation}
  \begin{pmatrix}
    \eta_{\mathrm{meas}}\\
    \eta'_{\mathrm{meas}}
  \end{pmatrix}
  \equiv
  \frac{\Sigma_{\Delta\delta_{\mathrm{c}}}}{\sigma_{\delta_{\mathrm{c}}}^2}
  =
  \begin{pmatrix}
    \eta_{\mathrm{lat}}\\
    \eta'_{\mathrm{lat}}
  \end{pmatrix}
  +
  \begin{pmatrix}
    \eta_{\mathrm{eff}}\\
    \eta'_{\mathrm{eff}}
  \end{pmatrix},
  \label{eq:eta_meas_vec}
\end{equation}
or, written compactly for both position and slope components,
\begin{equation}
  \eta_{\mathrm{meas}} = \eta_{\mathrm{lat}} + \eta_{\mathrm{eff}}.
  \label{eq:eta_meas}
\end{equation}
The same additive ambiguity applies to active energy-modulation dispersion
measurements whenever energy modulation is accompanied by correlated upstream
orbit or angle variations (or biased by beam-state correlations), so that
$\eta_{\mathrm{lat}}$ and $\eta_{\mathrm{eff}}$ cannot in general be separated
from a dispersion measurement alone.

Because conventional dispersion correction minimizes $\eta_{\mathrm{meas}}$
rather than $\eta_{\mathrm{lat}}$ directly, canceling $\eta_{\mathrm{meas}}$
can leave a finite residual lattice dispersion,
\begin{equation}
  \eta_{\mathrm{lat}} \simeq -\eta_{\mathrm{eff}}
  \label{eq:eta_residual}
\end{equation}
(and analogously $\eta'_{\mathrm{lat}} \simeq -\eta'_{\mathrm{eff}}$).
For a single bunch whose betatron coordinates are uncorrelated with its
intrinsic rms relative energy spread $\sigma_{\delta_{\mathrm{b}}}$, this
residual lattice dispersion enlarges the single-bunch projected geometric
emittance according to~\cite{Lee2019}
\begin{equation}
  \varepsilon_{\mathrm{proj}}^2 = \varepsilon_\beta^2 + \varepsilon_\beta \varepsilon_\eta,
  \qquad
  \varepsilon_\eta = \mathcal{H}\sigma_{\delta_{\mathrm{b}}}^2,
  \label{eq:eps_proj}
\end{equation}
where $\varepsilon_\beta$ is the intrinsic betatron emittance and the
dispersion invariant (curly-$\mathcal{H}$ function) is
\begin{equation}
  \mathcal{H} = \gamma_{\mathrm{CS}}\eta_{\mathrm{lat}}^2
  + 2\alpha\eta_{\mathrm{lat}}\eta'_{\mathrm{lat}}
  + \beta{\eta'_{\mathrm{lat}}}^2,
  \label{eq:curly-H}
\end{equation}
with $(\alpha, \beta, \gamma_{\mathrm{CS}})$ denoting the Courant--Snyder
parameters [$\gamma_{\mathrm{CS}} = (1+\alpha^2)/\beta$, distinguished from
the relativistic Lorentz factor $\gamma$ used below for normalized emittances].
In multi-shot measurements evaluated without subtracting centroid jitter, the
transverse orbit-jitter covariance $\Sigma_\Delta$ adds directly to the
single-bunch projected covariance matrix.

\subsection{Extended Emittance Diagnostics}
To provide a beam-state diagnostic independent of the measured-dispersion
interpretation, we define the extended emittance
\begin{equation}
  \varepsilon_D = \sqrt{\det\lr{\Sigma_D}}.
  \label{eq:eps_D}
\end{equation}
Since $\Delta$ has dimensions of length whereas $\Delta'$ and
$\delta_{\mathrm{c}}$ are dimensionless, $\varepsilon_D$ carries the same
dimensions ($\m\cdot\rad$) as geometric emittance and is proportional to the
occupied volume of the jitter distribution in the three-dimensional state space
$(\Delta,\Delta',\delta_{\mathrm{c}})$.
Writing
\begin{equation}
  \Sigma_D = D_\sigma R D_\sigma,
  \qquad
  D_\sigma = \mathrm{diag}\lr{\sigma_\Delta,\sigma_{\Delta'},\sigma_{\delta_{\mathrm{c}}}},
  \label{eq:Sigma_D_corr}
\end{equation}
where $R$ is the $3\times 3$ correlation matrix of $D$, one obtains
\begin{equation}
  \det\lr{\Sigma_D} = \sigma_\Delta^2\sigma_{\Delta'}^2\sigma_{\delta_{\mathrm{c}}}^2\det\lr{R}.
\end{equation}
Defining the jitter-amplitude scale and correlation factor
\begin{equation}
  \sigma_V = \sigma_\Delta\sigma_{\Delta'}\sigma_{\delta_{\mathrm{c}}},
  \qquad
  R_\rho = \sqrt{\det\lr{R}} \in [0, 1],
\end{equation}
leads to
\begin{equation}
  \varepsilon_D = \sigma_V R_\rho.
\end{equation}
Here $\sigma_V$ characterizes the overall jitter amplitude, whereas $R_\rho$
characterizes the correlation structure of the jitter state.
For mutually uncorrelated variables,
\begin{equation}
  \rho_{\Delta\Delta'} = \rho_{\Delta\delta_{\mathrm{c}}} = \rho_{\Delta'\delta_{\mathrm{c}}} = 0,
\end{equation}
which yields $R_\rho = 1$ and therefore $\varepsilon_D = \sigma_V$.
Conversely, as the jitter distribution approaches a linearly dependent,
rank-deficient state [$\mathrm{rank}\lr{\Sigma_D} < 3$], $R_\rho \to 0$ and
therefore $\varepsilon_D \to 0$.

Using the block structure of $\Sigma_D$ in Eq.~\eqref{eq:Sigma_D} and the
Schur complement identity, $\det\lr{\Sigma_D}$ can equivalently be written as
\begin{equation}
  \det\lr{\Sigma_D} = \sigma_{\delta_{\mathrm{c}}}^2 \det\lr{\Sigma_{\Delta|\delta_{\mathrm{c}}}},
  \label{eq:Schur}
\end{equation}
where the conditional transverse jitter covariance is
\begin{align}
  \Sigma_{\Delta|\delta_{\mathrm{c}}}
  &=
  \Sigma_\Delta
  - \frac{\Sigma_{\Delta\delta_{\mathrm{c}}}\Sigma_{\Delta\delta_{\mathrm{c}}}^{\top}}{\sigma_{\delta_{\mathrm{c}}}^2}
  \nonumber \\
  &=
  \Sigma_{\Delta_\beta}
  - \frac{\Sigma_{\Delta_\beta\delta_{\mathrm{c}}}\Sigma_{\Delta_\beta\delta_{\mathrm{c}}}^{\top}}{\sigma_{\delta_{\mathrm{c}}}^2},
  \label{eq:Sigma_cond}
\end{align}
which removes all linear energy-correlated motion (both lattice and effective
dispersion contributions).
Thus, $\varepsilon_D = \sigma_{\delta_{\mathrm{c}}}\sqrt{\det\lr{\Sigma_{\Delta|\delta_{\mathrm{c}}}}}$
directly measures the non-dispersive transverse jitter emittance scaled by
$\sigma_{\delta_{\mathrm{c}}}$.

\subsection{Invariance Under Dispersion Mixing and Linear Transport}
\label{ssec:invariance}
For an arbitrary dispersion pair $(\eta, \eta')$, define the linear dispersion
shear matrix
\begin{equation}
  C_\eta =
  \begin{pmatrix}
    1 & 0 & \eta\\
    0 & 1 & \eta'\\
    0 & 0 & 1
  \end{pmatrix}.
  \label{eq:C_eta}
\end{equation}
In this notation, Eq.~\eqref{eq:jitter_decomp} reads
$D = C_{\eta_{\mathrm{lat}}} D_\beta$, and any linear dispersion mixing or
subtraction (including transformation by $C_{\pm\eta_{\mathrm{meas}}}$) takes
the form $D' = C_\eta D$.
Since
\begin{equation}
  \det\lr{C_\eta} = 1,
\end{equation}
the covariance determinant is strictly preserved:
\begin{align}
  \det\lr{\Sigma_D}
  &= \det\lr{C_{\eta_{\mathrm{lat}}}\Sigma_{D_\beta}C_{\eta_{\mathrm{lat}}}^{\top}} \nonumber \\
  &= \det\lr{\Sigma_{D_\beta}},
\end{align}
and therefore $\varepsilon_D = \varepsilon_{D_\beta}$.
That is, $\varepsilon_D$ is invariant under simple dispersion-like linear
coordinate mixing (even though $\sigma_V$ and $R_\rho$ vary individually).

Furthermore, along an uncoupled, constant-energy linear transport section from
$s_1$ to $s_2$—free of RF or energy-compression cavities, synchrotron radiation
excitation, collective kicks, and nonlinear fields—the jitter state propagates
via the $3\times 3$ transfer matrix $M\lr{s_2, s_1}$,
\begin{align}
  D\lr{s_2} &= M\lr{s_2, s_1} D\lr{s_1},\\
  M &=
  \begin{pmatrix}
    M_{11} & M_{12} & M_{16}\\
    M_{21} & M_{22} & M_{26}\\
    0      & 0      & 1
  \end{pmatrix}.
  \label{eq:M_transfer}
\end{align}
Because the $2\times 2$ betatron submatrix is symplectic
($M_{11}M_{22} - M_{12}M_{21} = 1$), $\det\lr{M} = 1$, which implies
\begin{align}
  \det\lrany{[}{\Sigma_D\lr{s_2}}{]}
  &= \left[\det\lr{M}\right]^2 \det\lrany{[}{\Sigma_D\lr{s_1}}{]} \nonumber \\
  &= \det\lrany{[}{\Sigma_D\lr{s_1}}{]},
\end{align}
and hence $\varepsilon_D\lr{s_2} = \varepsilon_D\lr{s_1}$.
Consequently, neither static lattice dispersion nor simple dispersion-like
linear mixing can by itself explain a variation of $\varepsilon_D$ along the
beam transport line.
Any observed deviation from the constancy of $\varepsilon_D$ along $s$
therefore provides an independent diagnostic of non-dispersive beam-state
evolution, transverse coupling, nonlinear or collective effects, or
instrumental imperfections beyond the effective-dispersion framework.

\subsection{Transverse Correlation Norm}
\label{ssec:transverse_corr}
To quantify apparent $x\text{--}y$ correlations in the jitter ensemble along
the transport line, we form the $2\times 2$ cross-plane correlation matrix
between $(\Delta_x, \Delta'_x)$ and $(\Delta_y, \Delta'_y)$,
\begin{equation}
  \rho_{xy} =
  \begin{pmatrix}
    \rho_{\Delta_x\Delta_y}  & \rho_{\Delta_x\Delta'_y}\\
    \rho_{\Delta'_x\Delta_y} & \rho_{\Delta'_x\Delta'_y}
  \end{pmatrix},
  \label{eq:rho_xy}
\end{equation}
where $\rho_{ab} = \langle ab \rangle / (\sigma_a \sigma_b)$, and define its
Frobenius norm,
\begin{align}
  \|\rho_{xy}\|_{\mathrm{F}} &=
  \sqrt{
    \rho_{\Delta_x\Delta_y}^2
  + \rho_{\Delta_x\Delta'_y}^2
  + \rho_{\Delta'_x\Delta_y}^2
  + \rho_{\Delta'_x\Delta'_y}^2
  } \nonumber \\
  &\in [0, 2]. \label{eq:rho_xy_F}
\end{align}
A nonzero $\|\rho_{xy}\|_{\mathrm{F}}$ does not necessarily signify intrinsic
skew-quadrupole betatron coupling.
Decomposing each plane into its energy-decorrelated and linear dispersive parts,
$\Delta_u = \Delta_{u|\delta_{\mathrm{c}}} + \eta_{\mathrm{meas},u}\delta_{\mathrm{c}}$
($u = x, y$), gives
$\langle \Delta_x \Delta_y \rangle = \langle \Delta_{x|\delta_{\mathrm{c}}}\Delta_{y|\delta_{\mathrm{c}}} \rangle
+ \eta_{\mathrm{meas},x}\eta_{\mathrm{meas},y}\sigma_{\delta_{\mathrm{c}}}^2$.
Thus, even when the energy-decorrelated horizontal and vertical jitters are
mutually uncorrelated, the simultaneous presence of horizontal and vertical
dispersion produces cross-plane covariances
$\langle \Delta_x \Delta_y \rangle = \eta_{\mathrm{meas},x}\eta_{\mathrm{meas},y}\sigma_{\delta_{\mathrm{c}}}^2$
(and analogous angle terms), yielding a dispersion-mediated correlation that
increases in dispersive regions and diminishes where either dispersion
vanishes.
Evaluating $\|\rho_{xy}\|_{\mathrm{F}}$ together with the dispersion-based
indicator and the dispersion-invariant $\varepsilon_D$ therefore helps separate
dispersion-mediated apparent coupling from genuine non-dispersive coupling or
instrumental cross-plane leakage.

\section{Experimental Observations and Physical Interpretation}
\label{sec:observations}

\begin{figure}[t]
  \subfloat[BTp\label{fig:btp-line}]{
    \includegraphics[width=0.9\columnwidth]{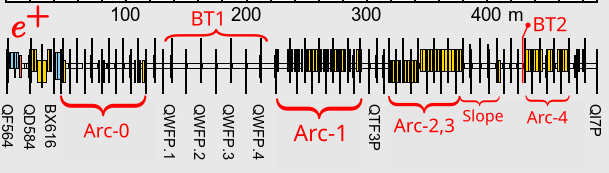}
  }\\
  \subfloat[BTe\label{fig:bte-line}]{
    \includegraphics[width=0.9\columnwidth]{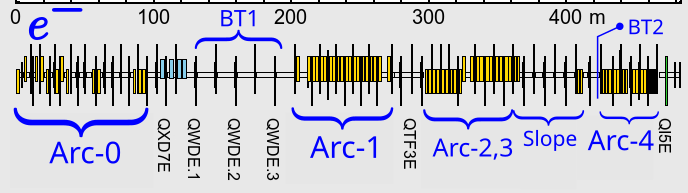}
  }
  \caption{Layout of the SuperKEKB (a)~positron (BTp) and (b)~electron (BTe) beam transport lines, showing the upstream (BT1) and downstream (BT2) emittance measurement sections and the arc regions.}
  \label{fig:bt-layout}
\end{figure}

\subsection{Beamlines and Analysis Procedure}
\label{ssec:setup}

To test the diagnostic framework developed in Sec.~\ref{sec:theory},
we analyze archived BPM and emittance measurement data from the SuperKEKB positron and electron beam transport lines (BTp and BTe),
whose layouts are shown in Fig.~\ref{fig:bt-layout}.
BTp and BTe transport $4~\GeV$ positron and $7~\GeV$ electron beams, respectively, from the injector linac to the low- and high-energy main rings~\cite{bib:SuperKEKB, Funakoshi_2024}.
In both transport lines, projected emittances are measured at an upstream straight section (BT1) using four wire scanners~\cite{bib:wire-scanner:2000}
and at a downstream section (BT2) via the quadrupole-scan (Q-scan) method~\cite{Minty_2003} using an optical transition radiation (OTR) screen.

For each archived data set, after excluding low-charge or post-beam-stop outlier shots, approximately 400 beam shots are collected at each BPM
to evaluate the shot-to-shot transverse orbit jitter $\Delta_{x,y}$ along the longitudinal coordinate $s$.
Each archived data set was recorded during the corresponding quadrupole-scan emittance measurement in Table~\ref{tab:emittance},
ensuring a stable beam condition without concurrent orbit or optics tuning and allowing direct comparison with the measured projected emittances.
Because the lattice optics downstream of the scanned quadrupole vary during the scan,
the three-BPM reconstruction and the resulting diagnostic profiles in Figs.~\ref{fig:eta}--\ref{fig:epsilon_D} are restricted to interior BPMs whose three-BPM stencils lie strictly upstream of the scanned quadrupole,
while the dispersive section used to infer $\delta_{\mathrm{c}}$ likewise lies upstream of it.
For each shot, the centroid energy deviation $\delta_{\mathrm{c}}$ is estimated from the orbit deviations relative to a predefined reference orbit across all available BPMs in the dispersive section
via a linear least-squares fit to the design dispersion pattern.
At each interior BPM, the transverse orbit and trajectory-angle jitter residuals $(\tilde{\Delta}_{x,y}, \tilde{\Delta}'_{x,y})$ relative to the design dispersion are reconstructed in both planes
via a three-BPM linear least-squares fit using the BPM and its immediate upstream and downstream neighbors together
with the design linear transfer matrices (the first and last BPMs serve only as boundary references).
A three-BPM stencil is retained only when all three constituent BPMs and the inferred $\delta_{\mathrm{c}}$ share an identical set of valid shots after outlier exclusion;
accordingly, data-set-dependent gaps (such as in the $s \approx 100\text{--}150~\mathrm{m}$ wire-scanner section of BTe) arise where archived shot counts differ across a stencil.
Specifically, the design dispersion contribution $\eta_{\mathrm{design}}\delta_{\mathrm{c}}$ is subtracted from the three BPM readings prior to the betatron least-squares fit
so that inhomogeneous bending terms cancel cleanly, and is not added back.
Consequently, the resulting residual dispersion-based indicator $\gamma\mathcal{H}_{\Delta\eta}\sigma_{\delta_{\mathrm{b}}}^2$ evaluates the Courant--Snyder invariant
of the residual measured dispersion
$\Delta\eta_{\mathrm{meas}} \equiv \eta_{\mathrm{meas}} - \eta_{\mathrm{design}} = (\eta_{\mathrm{lat}} - \eta_{\mathrm{design}}) + \eta_{\mathrm{eff}} \equiv \Delta\eta_{\mathrm{lat}} + \eta_{\mathrm{eff}}$,
which would vanish identically along the entire transport line for an ideal design lattice with ideal BPM calibration and $\eta_{\mathrm{eff}} = 0$,
while $\|\rho_{xy}\|_{\mathrm{F}}$ is likewise evaluated from the reconstructed residuals $(\tilde{\Delta}_{x,y}, \tilde{\Delta}'_{x,y})$.
Because subtracting $\eta_{\mathrm{design}}\delta_{\mathrm{c}}$ is a unimodular linear shear in the $(\Delta, \Delta', \delta_{\mathrm{c}})$ state space,
the extended emittance $\varepsilon_D$ is strictly invariant under this operation.
Furthermore, because the single-bunch rms relative energy spread $\sigma_{\delta_{\mathrm{b}}}$ cannot be measured routinely for every operating period and may vary slightly with beam species and machine conditions,
a fixed representative value of $\sigma_{\delta_{\mathrm{b}}} = 5\times 10^{-4}$ is adopted throughout the analysis; accordingly,
$\gamma\mathcal{H}_{\Delta\eta}\sigma_{\delta_{\mathrm{b}}}^2$ serves as a consistent diagnostic scale for comparing potential residual dispersive effects
along $s$ and across data sets rather than an exact single-bunch emittance increment.
Throughout this section, geometric quantities are scaled by the relativistic Lorentz factor $\gamma$ (with $v \simeq c$) to report normalized emittances and dispersion-based indicators.
Statistical uncertainties on $\gamma\mathcal{H}_{\Delta\eta}\sigma_{\delta_{\mathrm{b}}}^2$, $\|\rho_{xy}\|_{\mathrm{F}}$, and $\gamma\varepsilon_D$ in Figs.~\ref{fig:eta}--\ref{fig:epsilon_D} are evaluated
via nonparametric shot-level bootstrap resampling ($1000$ replicates drawn jointly across all BPMs) and represent finite-sample $68\%$ confidence intervals distinct from systematic optics or BPM calibration errors.

\subsection{Beamline Profiles of Jitter and Dispersion Diagnostics}
\label{ssec:profiles}

\begin{figure*}[t]
  \subfloat[BTp, $x$\label{fig:eta:btp:x}]{
    \includegraphics[width=0.47\textwidth]{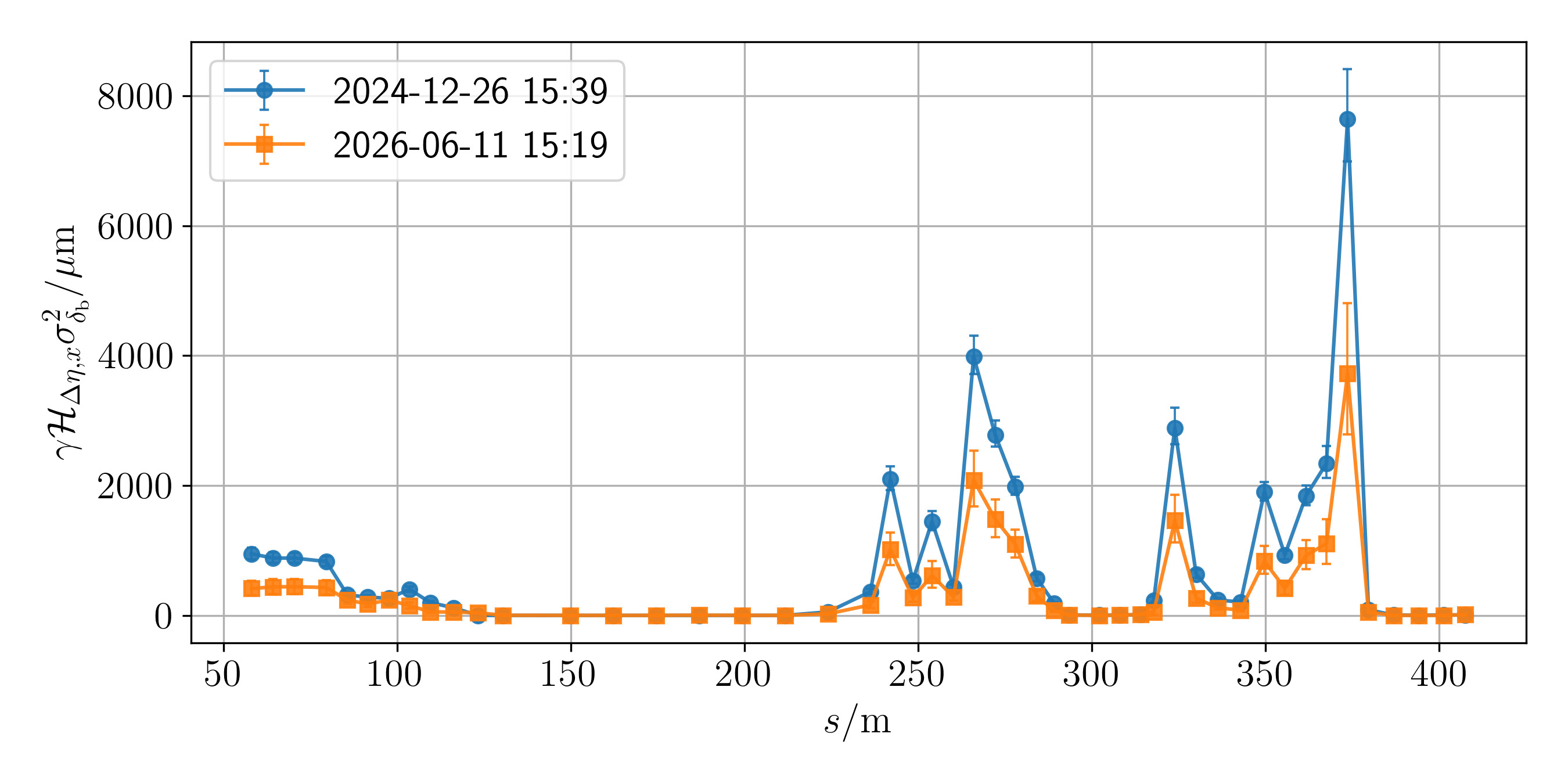}
  }
  \subfloat[BTe, $x$\label{fig:eta:bte:x}]{
    \includegraphics[width=0.47\textwidth]{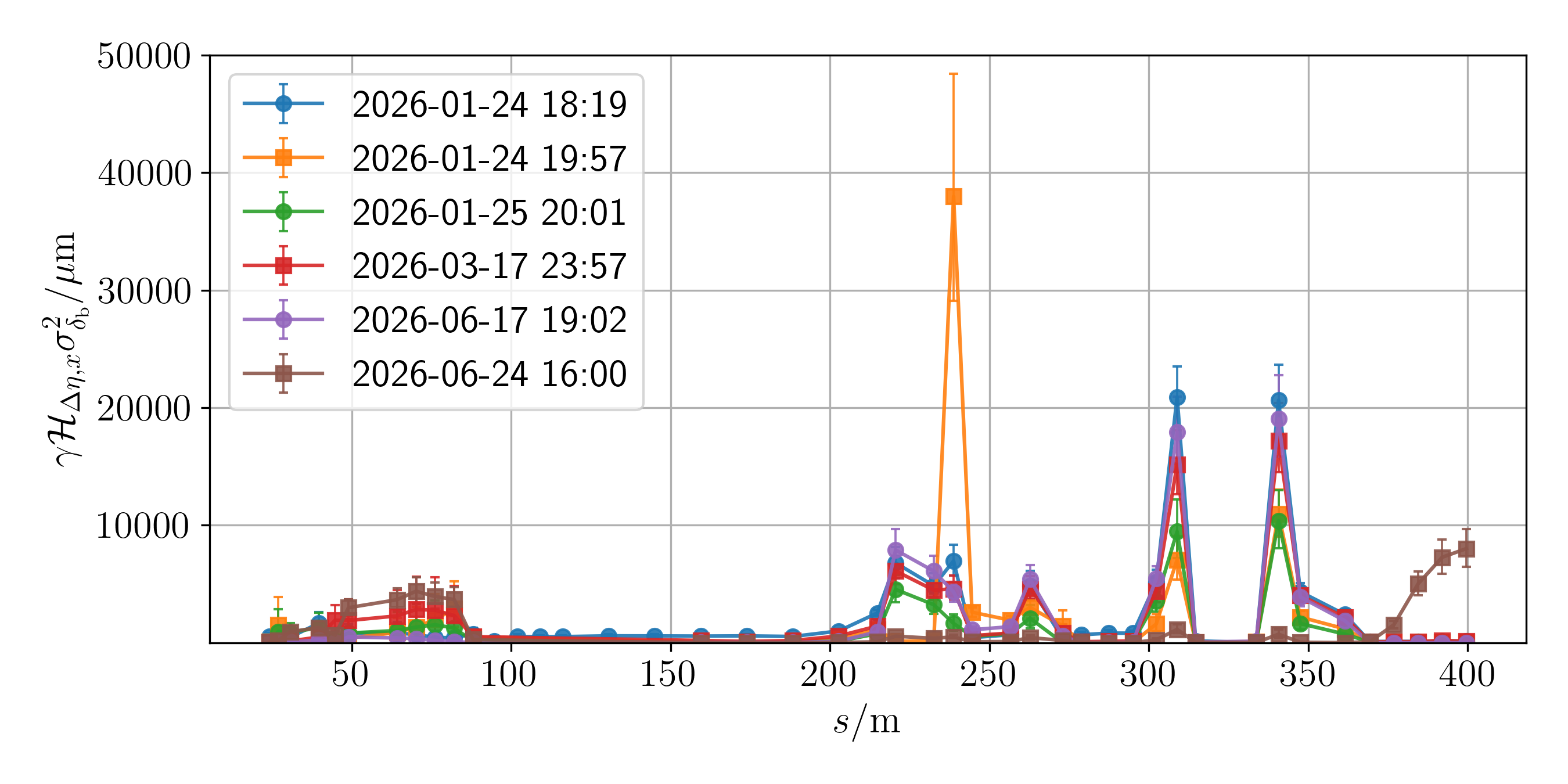}
  }\\
  \subfloat[BTp, $y$\label{fig:eta:btp:y}]{
    \includegraphics[width=0.47\textwidth]{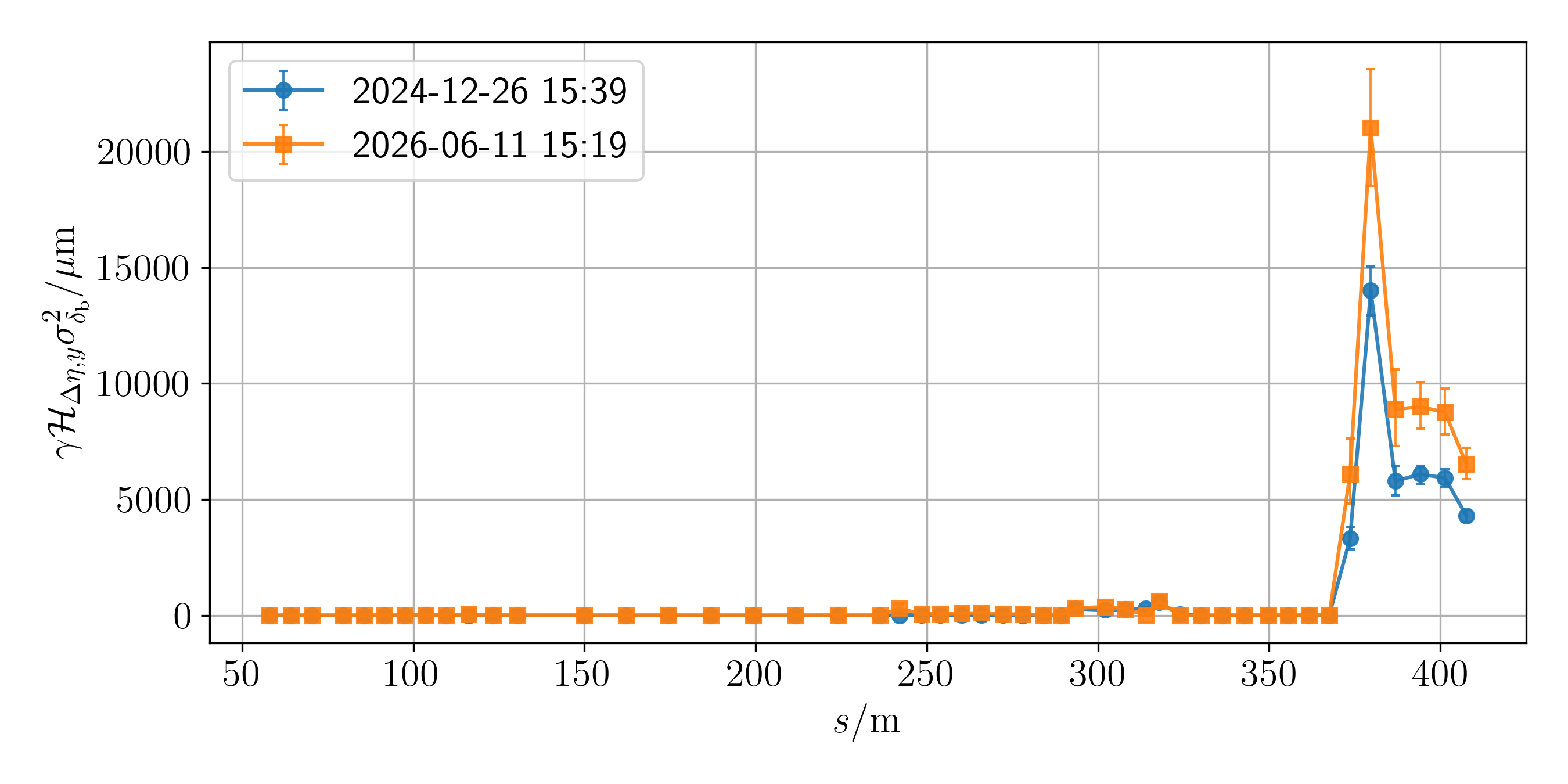}
  }
  \subfloat[BTe, $y$\label{fig:eta:bte:y}]{
    \includegraphics[width=0.47\textwidth]{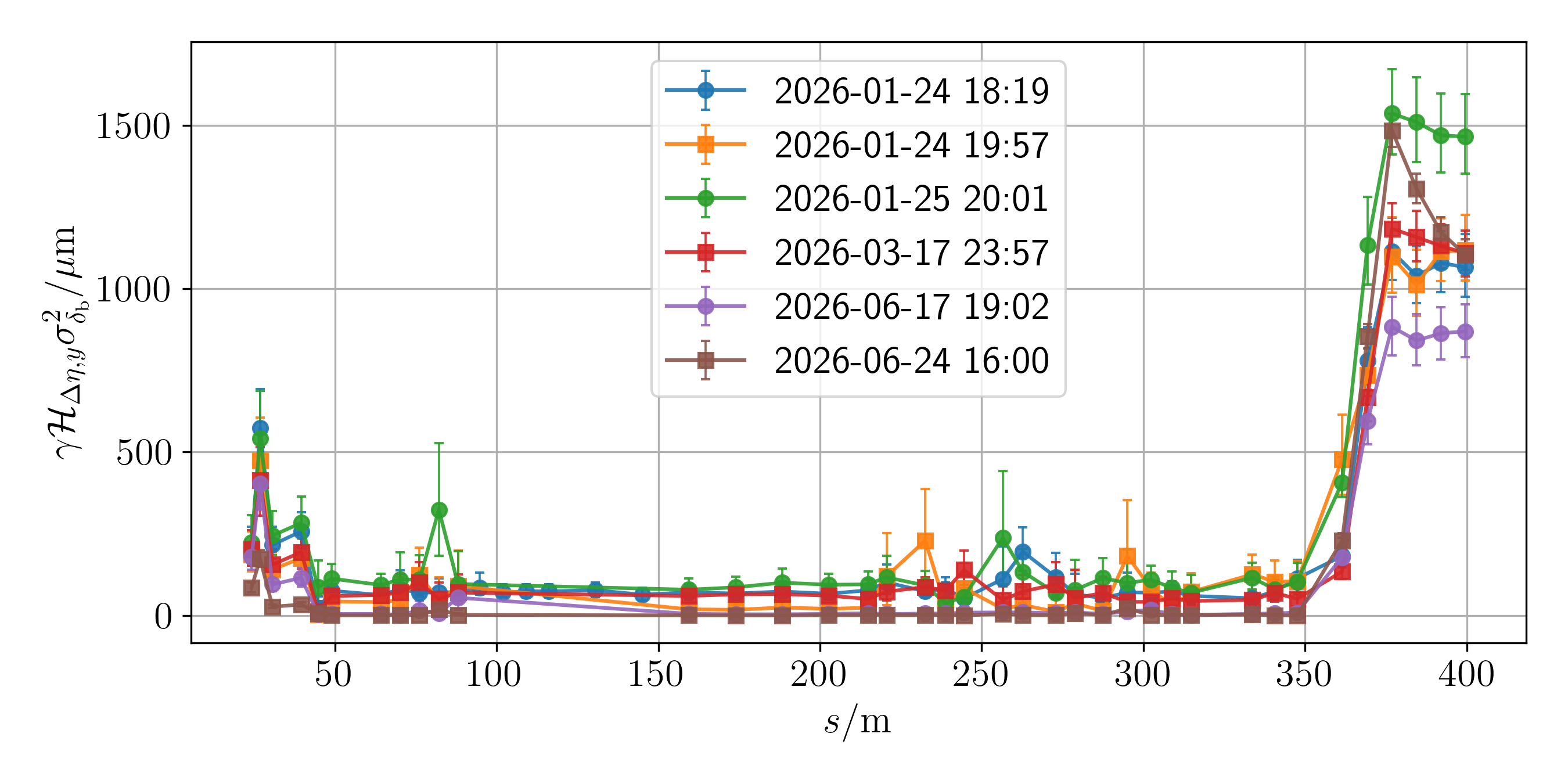}
  }
  \caption{
    Evaluated horizontal [(a)~BTp, (b)~BTe]  and vertical [(c)~BTp, (d)~BTe]  residual dispersion-based indicators
    $\gamma\mathcal{H}_{\Delta\eta,x}\sigma_{\delta_{\mathrm{b}}}^2$ and $\gamma\mathcal{H}_{\Delta\eta,y}\sigma_{\delta_{\mathrm{b}}}^2$
    (in $\mathrm{\mu m}$) along $s$,
    computed after subtracting the design dispersion contribution $\eta_{\mathrm{design}}\delta_{\mathrm{c}}$ in both planes prior to the three-BPM least-squares reconstruction,
    using a fixed representative single-bunch energy spread of $\sigma_{\delta_{\mathrm{b}}} = 5\times 10^{-4}$.
    For an ideal design lattice with ideal BPM calibration and $\eta_{\mathrm{eff}} = 0$, these quantities would vanish identically along $s$.
    Finite baselines and data-set variations reflect residual lattice dispersion and/or beam-state-dependent $\eta_{\mathrm{eff}}$,
    whereas localized enhancements inside dispersive arcs reflect incomplete cancellation of $\eta_{\mathrm{design}}$ due to $\delta_{\mathrm{c}}$-estimation scale errors or BPM response imbalance.
    Error bars represent 68\% nonparametric shot-level bootstrap confidence intervals (1000 resamples).
  }
  \label{fig:eta}
\end{figure*}

\begin{figure*}[t]
  \subfloat[BTp\label{fig:rho:btp}]{
    \includegraphics[width=0.47\textwidth]{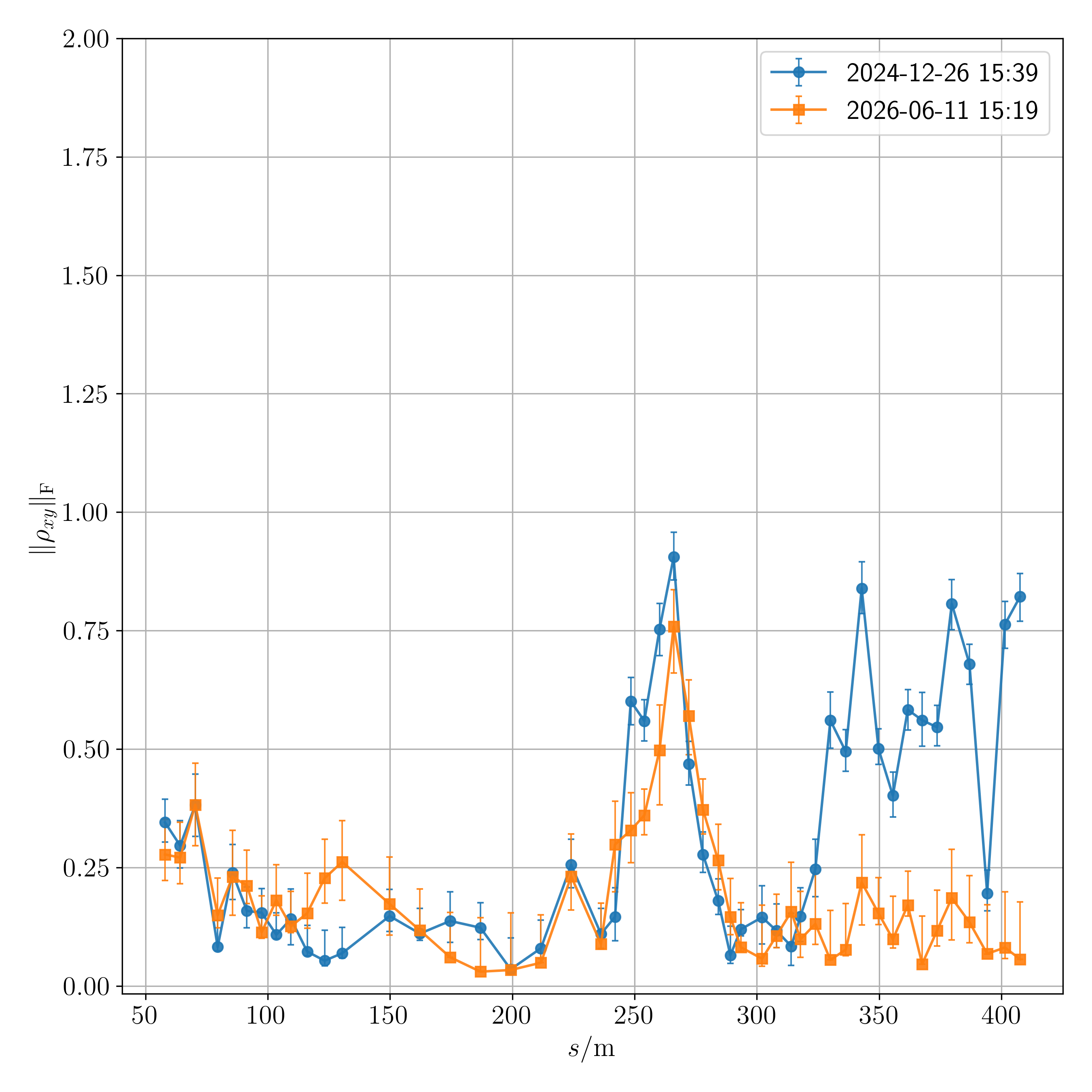}
  }
  \subfloat[BTe\label{fig:rho:bte}]{
    \includegraphics[width=0.47\textwidth]{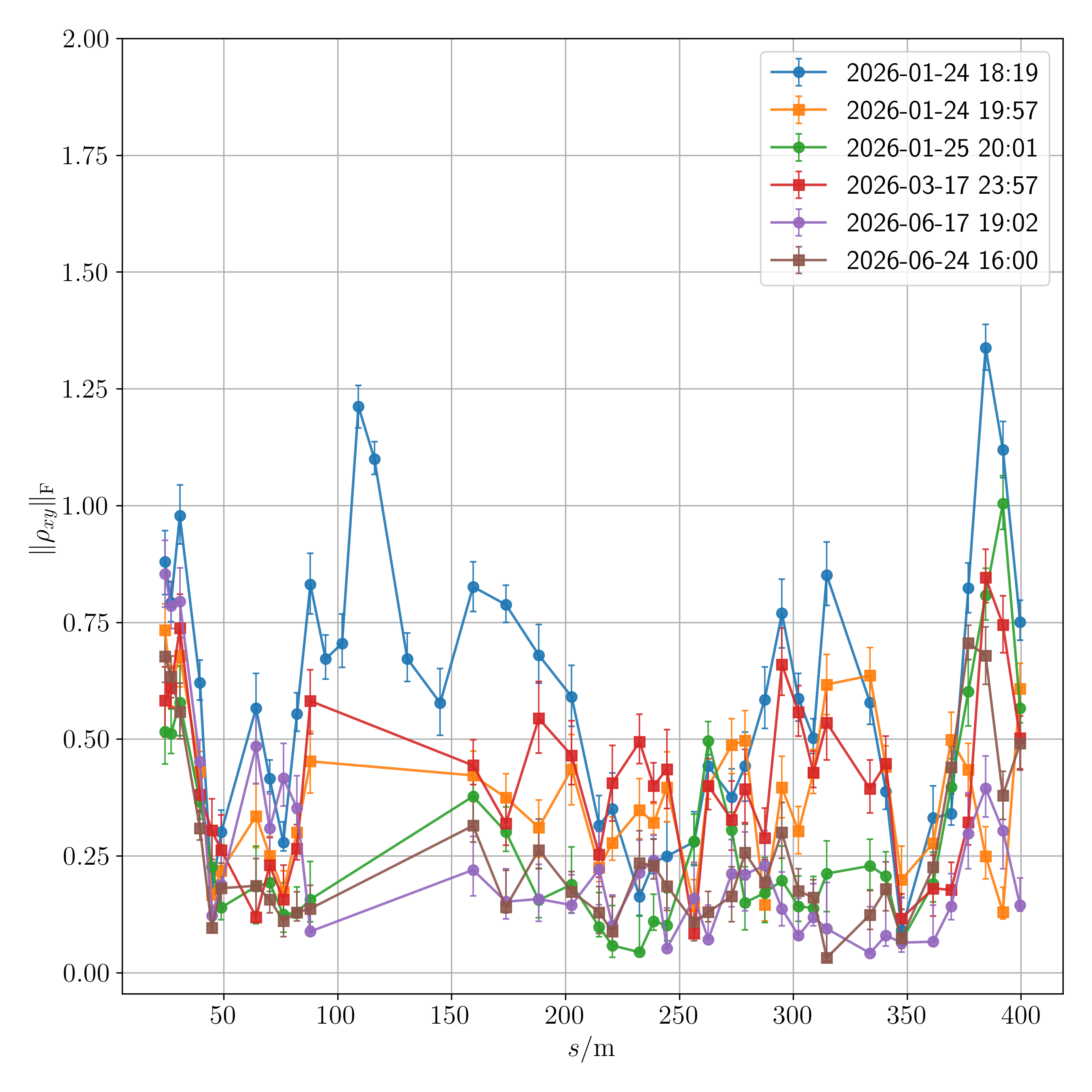}
  }
  \caption{
    Frobenius norm of the transverse correlation block $\|\rho_{xy}\|_{\mathrm{F}}$ along $s$ for (a)~BTp and (b)~BTe.
    Localized enhancements in dispersive arc regions reflect dispersion-mediated correlation structures rather than an intrinsic transverse coupling compensated by skew quadrupoles.
    Error bars are defined as in Fig.~\ref{fig:eta}.
  }
  \label{fig:rho}
\end{figure*}

\begin{figure*}[t]
  \subfloat[BTp, $x$\label{fig:epsilon_D:btp:x}]{
    \includegraphics[width=0.47\textwidth]{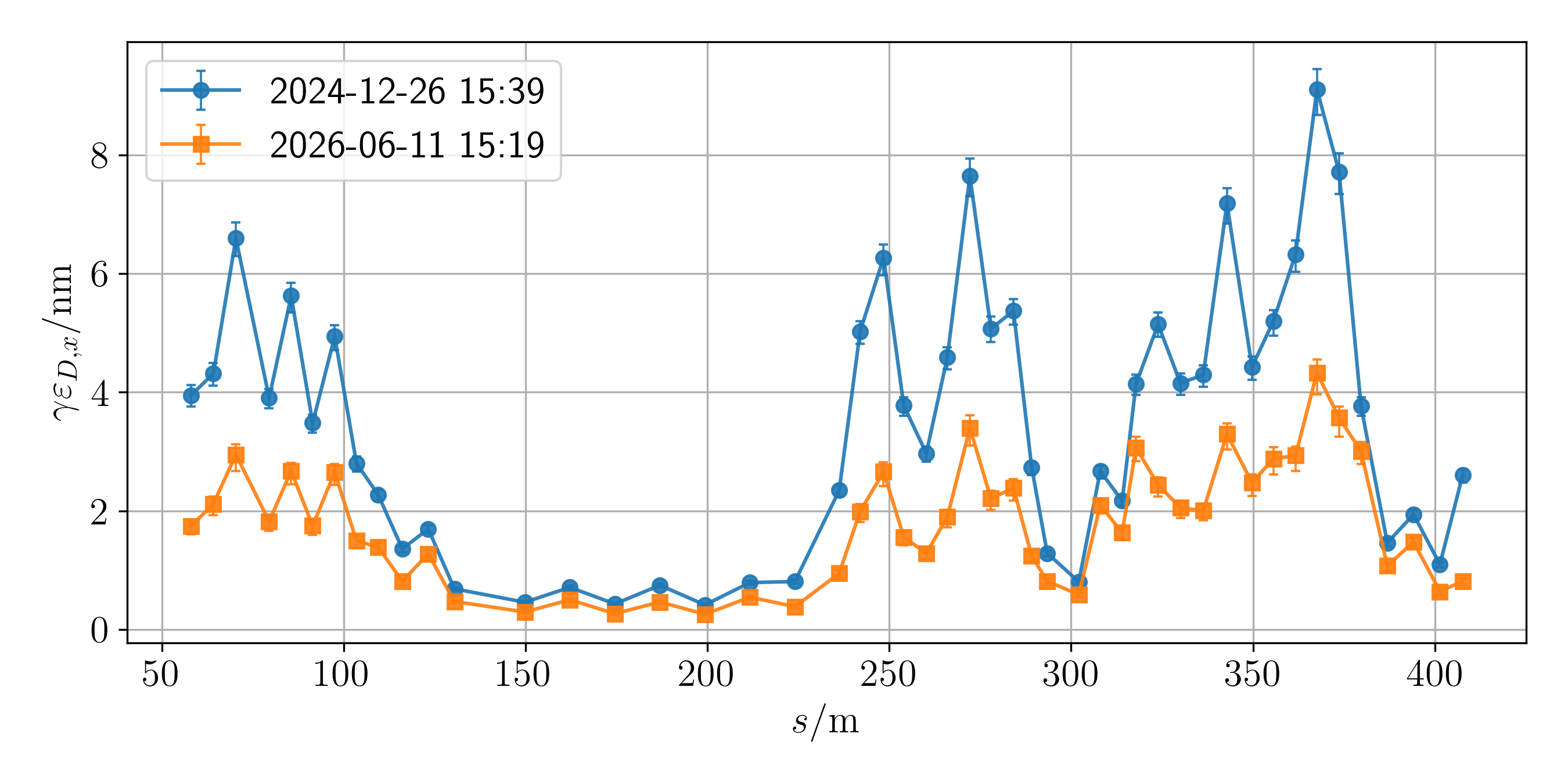}
  }
  \subfloat[BTe, $x$\label{fig:epsilon_D:bte:x}]{
    \includegraphics[width=0.47\textwidth]{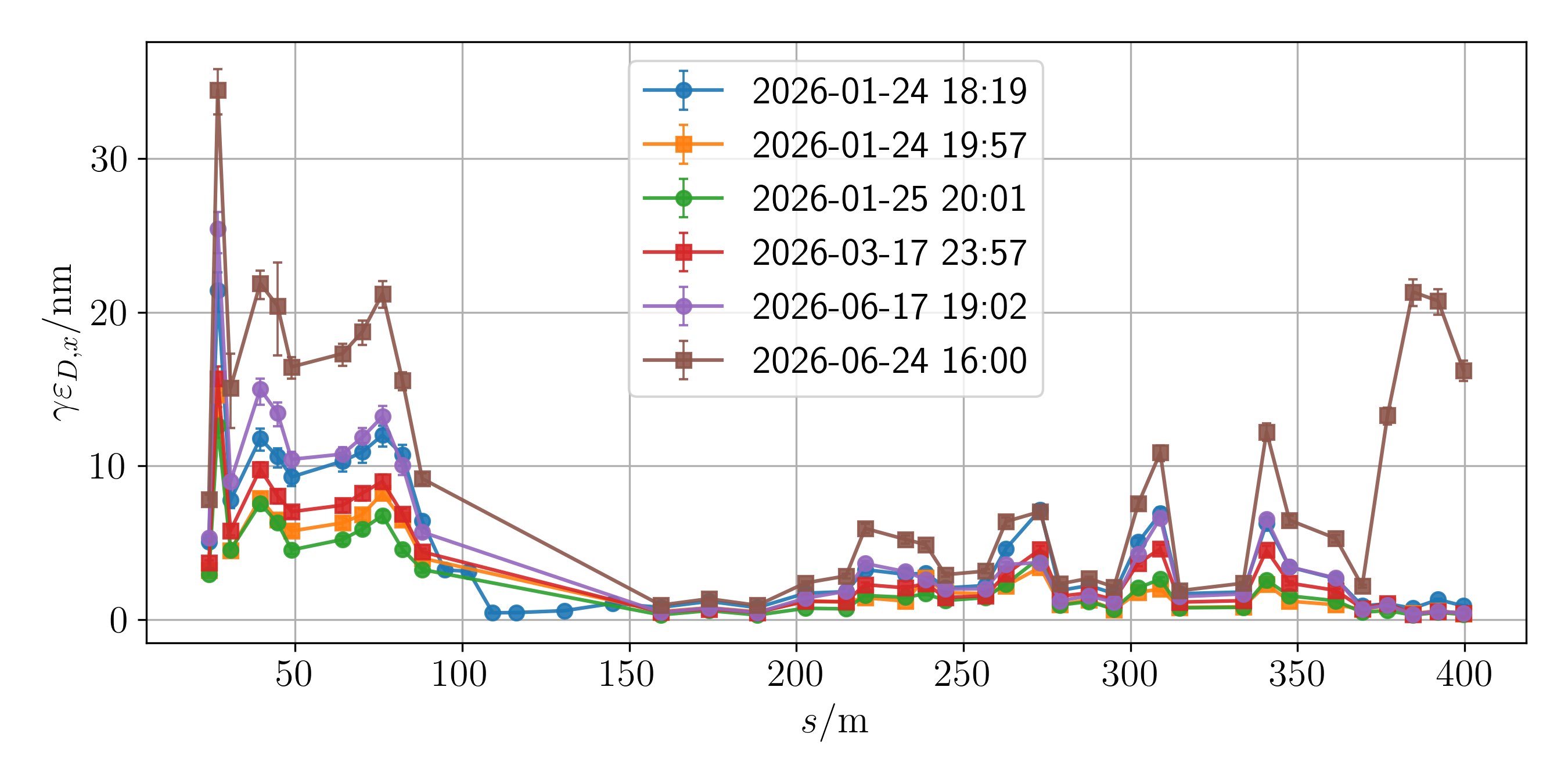}
  }\\
  \subfloat[BTp, $y$\label{fig:epsilon_D:btp:y}]{
    \includegraphics[width=0.47\textwidth]{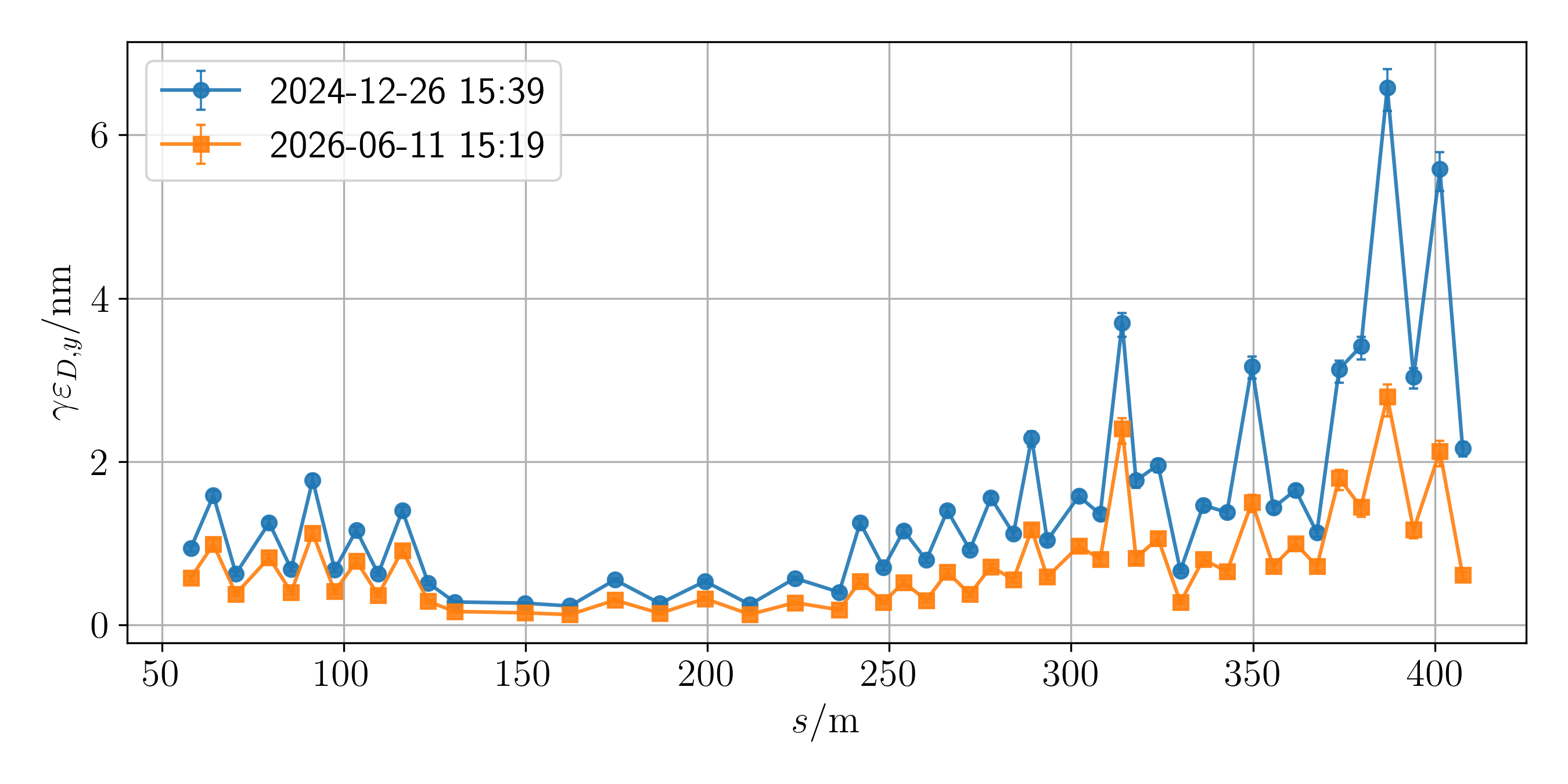}
  }
  \subfloat[BTe, $y$\label{fig:epsilon_D:bte:y}]{
    \includegraphics[width=0.47\textwidth]{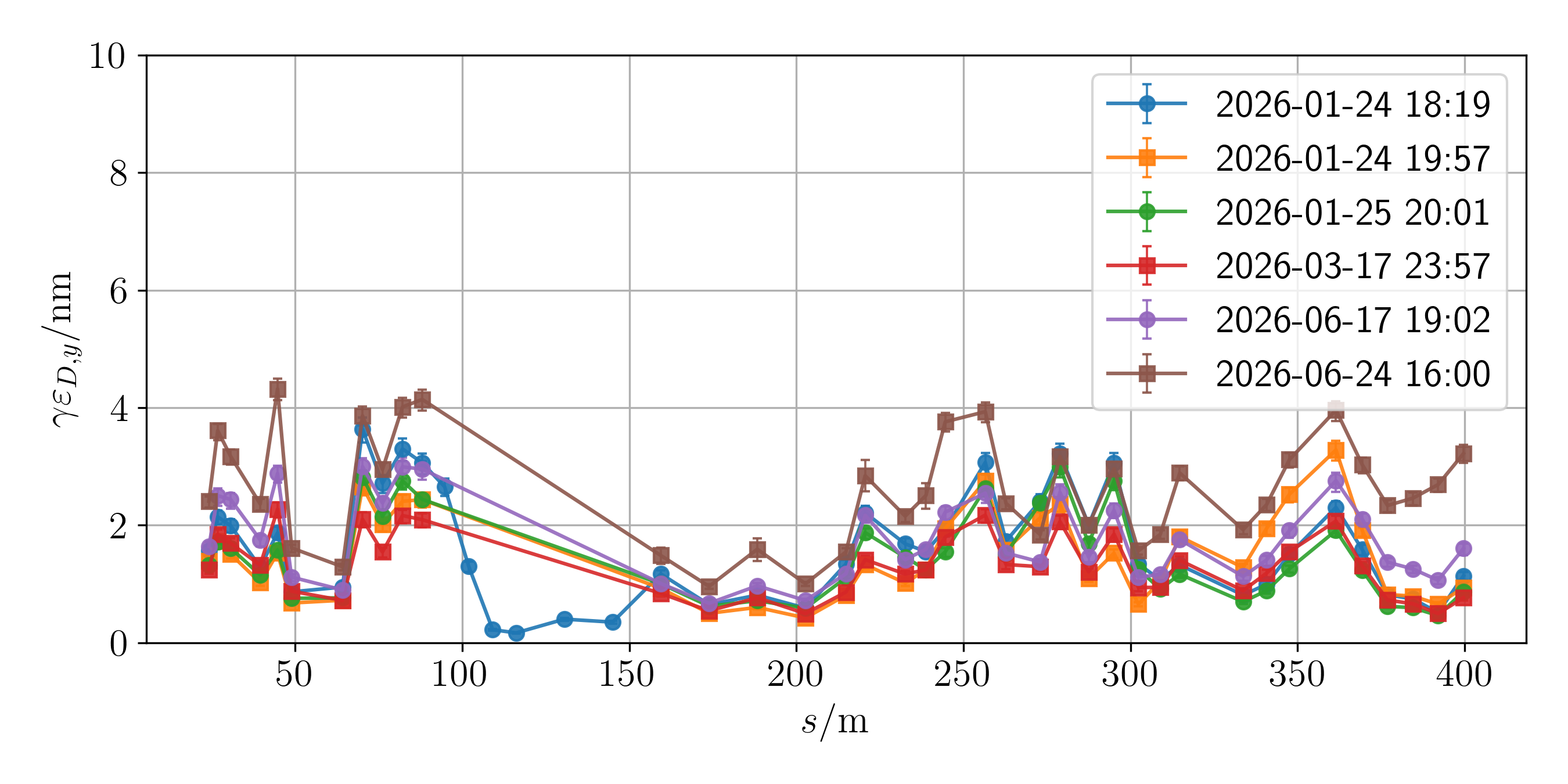}
  }
  \caption{
    Evaluated horizontal [(a)~BTp, (b)~BTe] and vertical [(c)~BTp, (d)~BTe] normalized extended emittances $\gamma\varepsilon_{D,x}$ and $\gamma\varepsilon_{D,y}$ (in $\mathrm{nm}$) along $s$ across data sets.
    Because $\varepsilon_D$ is invariant under linear dispersion mixing and uncoupled linear transport,
    variations across data sets or along $s$ indicate changes in the non-dispersive jitter correlation structure, coupling, nonlinearities, or instrumental response.
    Error bars are defined as in Fig.~\ref{fig:eta}.
  }
  \label{fig:epsilon_D}
\end{figure*}

A variation of $\eta_{\mathrm{eff}}$ does not directly imply emittance growth; however, it indicates that the measured dispersion can vary with the beam state even when the underlying lattice dispersion remains unchanged.
In BTp and BTe, examining the dispersion-based indicator $\gamma\mathcal{H}_{\Delta\eta}\sigma_{\delta_{\mathrm{b}}}^2$ evaluated from BPM position--$\delta_{\mathrm{c}}$ correlations (Fig.~\ref{fig:eta}),
the transverse correlation norm $\|\rho_{xy}\|_{\mathrm{F}}$ (Fig.~\ref{fig:rho}),
and the normalized extended emittance $\gamma\varepsilon_D$ (Fig.~\ref{fig:epsilon_D}) separately helps distinguish dispersion-related signatures from other forms of beam-state evolution.

First, the beamline profiles of the residual dispersion-based indicator
$\gamma\mathcal{H}_{\Delta\eta}\sigma_{\delta_{\mathrm{b}}}^2$ in
Fig.~\ref{fig:eta} are nonzero along both BTp and BTe even though the design
dispersion contribution has been subtracted in both planes.
Under ideal linear optics and ideal BPM calibration, a purely
beam-state-dependent effective dispersion $\eta_{\mathrm{eff}}$ (or an
upstream lattice dispersion error propagating freely downstream) yields a
constant Courant--Snyder invariant along $s$, whereas non-monotonic
enhancements localized within dispersive arcs indicate incomplete cancellation
of the large design dispersion---for example due to a scale error in the
inferred $\delta_{\mathrm{c}}$ (arising from $\eta_{\mathrm{eff}}$, residual
lattice dispersion, or BPM gain errors within the dispersive section used to
estimate $\delta_{\mathrm{c}}$) or spatially varying BPM response imbalance
($g_{x,y} \neq 1$, $\kappa_{x,y} \neq 0$) in Eq.~\eqref{eq:bpm_imbalance}.
It should be emphasized that
$\gamma\mathcal{H}_{\Delta\eta}\sigma_{\delta_{\mathrm{b}}}^2$ should not be
interpreted as a direct additive contribution to the single-bunch projected
emittance in Table~\ref{tab:emittance}: not only does the projected emittance
growth depend on the intrinsic betatron emittance
($\varepsilon_{\mathrm{proj}} = \sqrt{\varepsilon_{\beta}^2 + \varepsilon_{\beta}\mathcal{H}\sigma_{\delta_{\mathrm{b}}}^2}$),
but the measured residual $\Delta\eta_{\mathrm{meas}}$ reflects components left
uncorrected by dispersion tuning as well as subsequent drifts of the beam
state (which may either reinforce or partially cancel a prior compensation
such as $\Delta\eta_{\mathrm{lat}} \simeq -\eta_{\mathrm{eff}}$).
Rather, finite residual baselines and their pronounced variations across
operating periods serve as a practical indicator of how strongly residual
dispersive correlations and beam-state-dependent $\eta_{\mathrm{eff}}$ can
drift between tuning cycles, while localized arc-region peaks point to
incomplete cancellation of $\eta_{\mathrm{design}}$ rather than design
dispersion itself.

Second, the transverse correlation norm $\|\rho_{xy}\|_{\mathrm{F}}$ (Fig.~\ref{fig:rho}) exhibits a pronounced enhancement in the arc region (Arc-1) of BTp.
Because no dedicated skew-quadrupole coupling correction is applied to cancel genuine transverse coupling downstream,
an apparent $x\text{--}y$ correlation that rises in an arc and subsides downstream is more naturally understood as arising
from the simultaneous presence of horizontal and vertical dispersion (dispersion-mediated correlation, Sec.~\ref{ssec:transverse_corr}) rather than an uncompensated intrinsic betatron coupling that disappears on its own.
Evaluating $\|\rho_{xy}\|_{\mathrm{F}}$ together with $\gamma\mathcal{H}_{\Delta\eta}\sigma_{\delta_{\mathrm{b}}}^2$ (Fig.~\ref{fig:eta})
and $\varepsilon_D$---whose invariance under linear dispersion mixing and uncoupled linear transport was established in Sec.~\ref{ssec:invariance}---helps separate dispersion-driven correlation features
from genuine beam-state evolution or instrumental effects,
particularly when tracking relative variations of $\gamma\varepsilon_D$ (Fig.~\ref{fig:epsilon_D}) along $s$ or across operating periods at a fixed location.

\subsection{Comparison with Jitter-Inclusive Projected Emittances}
\label{ssec:emittance_comparison}

To assess how these beam-state indicators relate to actual injection performance,
Table~\ref{tab:emittance} summarizes the normalized projected emittances $\gamma\varepsilon_x$ and $\gamma\varepsilon_y$ measured at BT1 and BT2 using the multi-wire and Q-scan methods, respectively.
Because the primary objective is to improve injection efficiency into the main rings, these measurements are intentionally evaluated without subtracting shot-to-shot centroid jitter;
accordingly, the reported values represent jitter-inclusive projected emittances containing both single-bunch contributions (betatron and residual-dispersion terms) and ensemble orbit-jitter contributions.

\begin{table*}[t]
  \caption{
    Jitter-inclusive normalized projected emittances measured at BT1 (multi-wire) and BT2 (Q-scan) on different dates in (a)~BTp and (b)~BTe.
    Timestamps indicate the start time of each measurement and correspond to the data-set labels in Figs.~\ref{fig:eta}--\ref{fig:epsilon_D}.
    A dash (---) indicates that no valid measurement was recorded.
    Uncertainties represent $1\sigma$ fit errors.
    The columns $\text{BT2} - \text{BT1}$ list the net emittance differences for reference only,
    with uncertainties propagated in quadrature assuming independent BT1 and BT2 measurements;
    because dispersive and jitter contributions enter projected emittances nonlinearly through the covariance determinant [Sec.~\ref{ssec:dispersion_correction}, Eq.~\eqref{eq:eps_proj}],
    these differences do not represent additive contributions from individual sources.
  }
  \label{tab:emittance}
  \begin{ruledtabular}
    \begin{tabular}{lcccccc}
      Observable       &                \multicolumn{3}{c}{$\gamma\varepsilon_x/\um$} &                 \multicolumn{3}{c}{$\gamma\varepsilon_y/\um$} \\
      Location         &             BT1 &            BT2 & $\text{BT2} - \text{BT1}$ &             BT1 &             BT2 & $\text{BT2} - \text{BT1}$ \\
      \hline
      \multicolumn{5}{l}{(a) \textbf{BTp}} \\
      2024-12-26 15:39 & $120.0\pm 13.0$ & $169.3\pm 2.9$ &           $ 49.3\pm 13.3$ &   $10.2\pm 1.6$ &   $73.3\pm 1.3$ &           $ 63.1\pm  2.1$ \\
      2026-06-11 15:19 & $132.7\pm 19.5$ & $272.8\pm 5.8$ &           $140.1\pm 20.3$ &   $12.8\pm 2.4$ &   $35.5\pm 7.4$ &           $ 22.7\pm  7.8$ \\
      \hline
      \multicolumn{5}{l}{(b) \textbf{BTe}} \\
      2026-01-24 18:19 & $ 74.8\pm 18.7$ & $189.2\pm 3.1$ &           $114.4\pm 19.0$ & $ 83.2\pm 11.0$ & $153.6\pm  2.1$ &           $ 70.4\pm 11.2$ \\
      2026-01-24 19:57 & $124.6\pm 18.2$ & $206.7\pm 2.9$ &           $ 82.1\pm 18.4$ & $114.2\pm 20.7$ & $377.4\pm  5.1$ &           $263.2\pm 21.3$ \\
      2026-01-25 20:01 & $ 50.2\pm  5.2$ &            --- &                       --- & $ 53.7\pm  5.9$ & $118.3\pm  1.9$ &           $ 64.6\pm  6.2$ \\
      2026-03-17 23:57 & $ 63.8\pm 20.3$ & $205.6\pm 2.2$ &           $141.8\pm 20.4$ & $ 33.5\pm 14.9$ & $143.5\pm 10.6$ &           $110.0\pm 18.3$ \\
      2026-06-17 19:02 & $118.2\pm 16.0$ & $188.4\pm 3.4$ &           $ 70.2\pm 16.4$ & $ 36.1\pm  3.9$ & $105.3\pm  1.6$ &           $ 69.2\pm  4.2$ \\
      2026-06-24 16:00 & $ 99.8\pm 16.4$ & $288.5\pm 3.3$ &           $188.7\pm 16.7$ & $ 24.3\pm 11.2$ & $103.9\pm  1.1$ &           $ 79.6\pm 11.3$ \\
    \end{tabular}
  \end{ruledtabular}
\end{table*}

Across all available data sets in both BTp and BTe, both $\gamma\varepsilon_x$ and $\gamma\varepsilon_y$ increase from BT1 to BT2.
Comparing Table~\ref{tab:emittance} with Figs.~\ref{fig:eta}--\ref{fig:epsilon_D} reveals three notable features.
First, in BTe, the vertical dispersion-based indicator $\gamma\mathcal{H}_{\Delta\eta,y}\sigma_{\delta_{\mathrm{b}}}^2$ in Fig.~\ref{fig:eta:bte:y} remains small over most of the transport line
(over an order of magnitude below Fig.~\ref{fig:eta:bte:x} and \ref{fig:eta:btp:y}, apart from localized enhancement in the downstream slope region),
whereas $\gamma\varepsilon_y$ nevertheless exhibits substantial growth from BT1 to BT2 in every data set.
This indicates that relying on $\eta_{\mathrm{meas}}$-based observables alone is insufficient to diagnose vertical emittance degradation,
consistent with the ambiguity between $\eta_{\mathrm{lat}}$ and $\eta_{\mathrm{eff}}$ discussed in Sec.~\ref{ssec:dispersion_correction} as well as the possible involvement of non-dispersive mechanisms.

Second, the downstream vertical emittance $\gamma\varepsilon_{y,\mathrm{BT2}}$
and its growth $\Delta(\gamma\varepsilon_y) \equiv \gamma\varepsilon_{y,\mathrm{BT2}} - \gamma\varepsilon_{y,\mathrm{BT1}}$ distinguish the periods with elevated $\|\rho_{xy}\|_{\mathrm{F}}$
in the dispersive arcs from the baseline regime in Fig.~\ref{fig:rho}.
In BTp, reducing $\|\rho_{xy}\|_{\mathrm{F}}$ downstream between 2024-12-26 and 2026-06-11 is accompanied by a reduction in the BT2 vertical emittance
from $73.3 \pm 1.3$ to $35.5 \pm 7.4~\mathrm{\mu m}$ ($\Delta(\gamma\varepsilon_y)$ decreasing from $63.1 \pm 2.1$ to $22.7 \pm 7.8~\mathrm{\mu m}$).
In BTe, the three data sets whose $\|\rho_{xy}\|_{\mathrm{F}}$ remains at the lower baseline in Arc-2,3 (2026-01-25, 2026-06-17, and 2026-06-24)
all maintain the lowest BT2 vertical emittances ($103.9\text{--}118.3~\mathrm{\mu m}$) with a consistent baseline increase
of $\Delta(\gamma\varepsilon_y) \simeq 64.6\text{--}79.6~\mathrm{\mu m}$ (weighted mean $68.8 \pm 3.3~\mathrm{\mu m}$),
even though localized $\|\rho_{xy}\|_{\mathrm{F}}$ enhancements appear in the downstream slope region ($s \approx 365\text{--}405~\mathrm{m}$)
alongside the rise in $\gamma\mathcal{H}_{\Delta\eta,y}\sigma_{\delta_{\mathrm{b}}}^2$ [Fig.~\ref{fig:eta:bte:y}].
By contrast, the remaining three BTe data sets exhibiting elevated $\|\rho_{xy}\|_{\mathrm{F}}$ in Arc-2,3 correspond directly to the three largest BT2 vertical emittances in Table~\ref{tab:emittance}(b):
2026-01-24 19:57 ($\|\rho_{xy}\|_{\mathrm{F}}$ rising to $\sim 0.63\text{--}0.65$,
with $\Delta(\gamma\varepsilon_y) = 263.2 \pm 21.3~\mathrm{\mu m}$ reaching $377.4 \pm 5.1~\mathrm{\mu m}$,
starting from an already elevated BT1 value of $114.2 \pm 20.7~\mathrm{\mu m}$),
2026-01-24 18:19 (reaching $153.6 \pm 2.1~\mathrm{\mu m}$ from an elevated BT1 value of $83.2 \pm 11.0~\mathrm{\mu m}$, with a difference of $\Delta(\gamma\varepsilon_y) = 70.4 \pm 11.2~\mathrm{\mu m}$),
and 2026-03-17 23:57 ($\Delta(\gamma\varepsilon_y) = 110.0 \pm 18.3~\mathrm{\mu m}$ reaching $143.5 \pm 10.6~\mathrm{\mu m}$, a modest $2.2\sigma$ excess above the three-set baseline).
Within the range strictly upstream of the scanned quadrupole, no sharp downstream-end rise appears in $\gamma\varepsilon_{D,y}$ even for 2026-01-24 19:57,
underscoring that hidden residual vertical lattice dispersion, upstream beam-state degradation, or perturbations downstream of the last valid three-BPM stencil must be considered alongside the correlation profiles.

Third, the horizontal emittance growth and the extended emittance profiles in Fig.~\ref{fig:epsilon_D} reveal two distinct regimes.
Within the range strictly upstream of the scanned quadrupole, the only pronounced downstream-end enhancement in Fig.~\ref{fig:epsilon_D:bte:x} appears in the horizontal extended emittance $\gamma\varepsilon_{D,x}$
for BTe on 2026-06-24 at 16:00 (recorded during recovery after an unscheduled facility power outage),
which coincides directly with the largest BT2 horizontal emittance ($288.5 \pm 3.3~\mathrm{\mu m}$) and the largest horizontal growth ($\Delta(\gamma\varepsilon_x) = 188.7 \pm 16.7~\mathrm{\mu m}$) in Table~\ref{tab:emittance}.
Because this downstream rise breaks the uncoupled linear transport invariance of $\varepsilon_D$ selectively in a single data set and exclusively
in the horizontal plane---while the vertical plane in the same data set starts from the smallest BT1 value ($24.3 \pm 11.2~\mathrm{\mu m}$),
shows no downstream rise in $\gamma\varepsilon_{D,y}$ and low Arc-2,3 $\|\rho_{xy}\|_{\mathrm{F}}$,
and remains at the baseline vertical difference ($\Delta(\gamma\varepsilon_y) = 79.6 \pm 11.3~\mathrm{\mu m}$ reaching $103.9 \pm 1.1~\mathrm{\mu m}$)---it points to a plane-selective,
beam-state-dependent violation of uncoupled linear transport (such as localized horizontal jitter excitation or nonlinear/optics perturbations) rather than a static BPM gain factor.
Conversely, substantial horizontal emittance growth also occurs without a corresponding downstream rise in $\gamma\varepsilon_{D,x}$,
notably in BTp on 2026-06-11 ($132.7 \pm 19.5$ to $272.8 \pm 5.8~\mathrm{\mu m}$) and in BTe on 2026-03-17 ($63.8 \pm 20.3$ to $205.6 \pm 2.2~\mathrm{\mu m}$).
Because the measured emittance integrates dispersive jitter, transverse coupling, non-dispersive jitter captured by $\varepsilon_D$, and single-bunch optics effects,
this contrast confirms that multiple mechanisms contribute concurrently and must be disentangled rather than attributed to measured dispersion alone.

\section{Discussion}
\label{sec:discussion}

The theoretical framework and experimental observations presented above
underscore the necessity of distinguishing how dispersion enters routine
measurements from how the underlying beam-jitter state evolves along a
transport line.
Because operational emittance evaluations for ring injection include
shot-to-shot jitter, the measured projected emittance at a downstream station
reflects a superposition of single-bunch betatron emittance, residual lattice
dispersion $\eta_{\mathrm{lat}}$, dispersive jitter governed by
$\eta_{\mathrm{meas}} = \eta_{\mathrm{lat}} + \eta_{\mathrm{eff}}$,
transverse correlations, and non-dispersive jitter growth.

From a practical tuning standpoint, minimizing $\eta_{\mathrm{meas}}$ alone is
inherently ambiguous: canceling $\eta_{\mathrm{meas}}$ can leave a finite
residual lattice dispersion $\eta_{\mathrm{lat}} \simeq -\eta_{\mathrm{eff}}$,
potentially degrading the downstream projected emittance in both multi-wire and
Q-scan measurements.
The BTe observations are consistent with this limitation, as substantial
vertical emittance growth persists even when the $\eta_{\mathrm{meas}}$-based
vertical indicator $\gamma\mathcal{H}_{\Delta\eta,y}\sigma_{\delta_{\mathrm{b}}}^2$ remains small along the line.
At the same time, apparent transverse correlations in dispersive regions such as Arc-1 of BTp should not be interpreted solely as intrinsic skew-quadrupole coupling
without checking for simultaneous horizontal and vertical dispersion; nevertheless, the consistent suppression of downstream vertical emittance
alongside lower $\|\rho_{xy}\|_{\mathrm{F}}$ in the dispersive arcs (particularly Arc-2,3 of BTe and downstream of Arc-1 in BTp)
in both BTp and BTe suggests that monitoring $\|\rho_{xy}\|_{\mathrm{F}}$ provides practical sensitivity to excessive vertical blowup.

In addition to intrinsic beam-state correlations ($\eta_{\mathrm{eff}}$),
instrumental imperfections in BPMs---specifically electrode gain imbalance and cross-plane coupling,
which are well known locally to leak horizontal displacements into apparent vertical position and dispersion readings~\cite{Rubin_2010}
and to bias trajectory-based one-pass optics reconstruction~\cite{Zhang_2018}---provide a concrete mechanism that realizes the same dispersion-correction ambiguity.
To first order around a reference orbit, a BPM response imbalance---such as
gain or attenuation mismatch among pickup electrodes and readout chains---scales
and mixes small horizontal and vertical readings as
\begin{equation}
  \begin{pmatrix} \Delta_x \\ \Delta_y \end{pmatrix}_{\mathrm{meas}}
  =
  \begin{pmatrix} g_x & \kappa_y \\ \kappa_x & g_y \end{pmatrix}
  \begin{pmatrix} \Delta_x \\ \Delta_y \end{pmatrix}_{\mathrm{true}},
  \label{eq:bpm_imbalance}
\end{equation}
where static zeroth-order offsets cancel in differential dispersion and jitter
evaluations (or are absorbed into beam-based alignment), $g_x$ and $g_y$
denote effective gain factors (unity for an ideally calibrated BPM), and
$\kappa_x$ and $\kappa_y$ denote effective dimensionless cross-plane
contamination factors (which in general can also acquire orbit-offset
dependence through higher-order nonlinear BPM responses).
In dispersive regions where the true horizontal dispersion response
$|\eta_{\mathrm{true},x}| = |\eta_{\mathrm{lat},x} + \eta_{\mathrm{eff},x}|$
is large, even a small $\kappa_x$ introduces a spurious vertical dispersion
contribution $\kappa_x \eta_{\mathrm{true},x}$ into $\eta_{\mathrm{meas},y}$.
Attempting to null $\eta_{\mathrm{meas},y}$ then induces an actual residual vertical lattice dispersion $\eta_{\mathrm{lat},y} \simeq -\eta_{\mathrm{eff},y} - (\kappa_x/g_y)\eta_{\mathrm{true},x}$,
increasing $\mathcal{H}_y$ downstream while keeping the measured vertical dispersion indicator small.
Moreover, unlike the unimodular dispersion mixing $C_\eta$ in
Eq.~\eqref{eq:C_eta} and the symplectic linear transport $M$ in
Eq.~\eqref{eq:M_transfer}, spatially varying BPM gain errors ($g_{x,y} \neq 1$)
and cross-plane leakage ($\kappa_{x,y} \neq 0$) violate the invariance of
$\varepsilon_D$ by distorting the reconstructed $(\Delta, \Delta',
\delta_{\mathrm{c}})$ phase-space volume and injecting non-dispersive motion
from the orthogonal plane, thereby generating apparent variations in both
$\|\rho_{xy}\|_{\mathrm{F}}$ and $\gamma\varepsilon_D$ along the beamline.
Distinguishing genuine optics or beam-state evolution from BPM response
imbalance therefore requires verifying BPM readout balance alongside the
beam-based diagnostics proposed here.

Equally important is recognizing the physical scale and complementary role of the extended emittance $\varepsilon_D$.
From the Schur-complement relation in Sec.~\ref{sec:theory}, the normalized extended emittance satisfies $\gamma\varepsilon_D = \sigma_{\delta_{\mathrm{c}}}\,\gamma\sqrt{\det\lr{\Sigma_{\Delta|\delta_{\mathrm{c}}}}}$,
meaning that it scales the non-dispersive transverse jitter emittance by the centroid energy-jitter level $\sigma_{\delta_{\mathrm{c}}}$.
For a representative centroid energy jitter of $\sigma_{\delta_{\mathrm{c}}} \sim 10^{-4}\text{--}10^{-3}$,
values of $\gamma\varepsilon_D$ reaching up to $\sim 35~\mathrm{nm}$ in Fig.~\ref{fig:epsilon_D} correspond to non-dispersive transverse jitter emittances of
$\sim 35\text{--}350~\mathrm{\mu m}$, comparable in magnitude to the jitter-inclusive projected emittances in Table~\ref{tab:emittance}.
This scaling also clarifies how $\gamma\varepsilon_D$ should be interpreted in practice: within a single data set along a constant-energy transport line, $\sigma_{\delta_{\mathrm{c}}}$ is fixed,
so spatial variations of $\gamma\varepsilon_D(s)$ strictly isolate violations of the uncoupled linear invariance in Eqs.~\eqref{eq:C_eta} and~\eqref{eq:M_transfer}---namely
non-dispersive jitter evolution, transverse coupling, nonlinearities, or spatially varying BPM response imbalance.
Unlike global SVD-based mode decompositions across an entire single-pass beamline~\cite{Irwin_1999},
the local phase-space determinant $\varepsilon_D(s)$ provides a compact invariant against linear dispersion mixing that can be tracked directly as a function of $s$ to pinpoint
where uncoupled linear transport or readout fidelity breaks down.
When comparing absolute values of $\gamma\varepsilon_D$ across different operating periods, however, variations in $\sigma_{\delta_{\mathrm{c}}}$ also contribute alongside changes in the transverse jitter state.

Another essential distinction lies between bunch-centroid (first-moment) diagnostics and single-bunch internal (second-moment) dynamics.
Because $\eta_{\mathrm{meas}}$, $\|\rho_{xy}\|_{\mathrm{F}}$, and $\varepsilon_D$ are all constructed from shot-to-shot centroid covariances measured by BPMs,
they are inherently insensitive to physical processes that enlarge the internal single-bunch phase-space distribution without perturbing the bunch centroid.
In the SuperKEKB electron transport line, for example, incoherent and coherent synchrotron radiation (ISR and CSR) have been evaluated as contributors to horizontal single-bunch emittance growth~\cite{Funakoshi_2024},
yet such known intra-bunch effects alone do not fully account for the emittance blowup observed in BTp and BTe.
The fact that horizontal emittance growth and the baseline vertical growth observed even at low $\|\rho_{xy}\|_{\mathrm{F}}$ do not scale uniformly
with either $\gamma\mathcal{H}_{\Delta\eta}\sigma_{\delta_{\mathrm{b}}}^2$ or $\gamma\varepsilon_D$ therefore reflects this boundary: no single centroid-based observable serves as a universal predictor of transport-line blowup,
because intra-bunch dynamics, residual lattice dispersion, centroid-jitter evolution, and BPM readout imperfections can act concurrently.

Table~\ref{tab:diagnostic_matrix} summarizes how joint patterns of the $\eta_{\mathrm{meas}}$-based dispersion indicator,
$\|\rho_{xy}\|_{\mathrm{F}}$, $\gamma\varepsilon_D$, and jitter-inclusive projected emittances map onto candidate physical and instrumental mechanisms.
Combining these complementary beam-based indicators with targeted BPM readout balance verification establishes a practical diagnostic workflow for
disentangling dispersion-mediated effects, non-dispersive jitter evolution, optics or intra-bunch degradation, and readout artifacts in beam transport lines.

\begin{table*}[t]
  \centering
  \caption{Diagnostic mapping between multi-observable patterns along the transport line and candidate physical or instrumental mechanisms, together with representative observations in BTp and BTe.}
  \label{tab:diagnostic_matrix}
  \begin{tabular*}{\textwidth}{@{\extracolsep{\fill}}p{0.29\textwidth}p{0.42\textwidth}p{0.21\textwidth}}
    \hline\hline
    Observed diagnostic pattern & Candidate physical or instrumental mechanisms & Representative case \\
    \hline
    Localized $\|\rho_{xy}\|_{\mathrm{F}}$ peak inside an arc that subsides downstream
    & Dispersion-mediated $x\text{--}y$ correlation from simultaneous horizontal and vertical dispersion, or cross-plane BPM leakage in high-$|\eta_x|$ regions & Arc-1 of BTp; Fig.~\ref{fig:rho:btp} \\[0.5em]
    Data-set-specific, plane-selective downstream rise in $\gamma\varepsilon_{D,x}$ (breaking $\varepsilon_D$ invariance along $s$) coinciding with large $\gamma\varepsilon_x$ growth
    & Non-dispersive horizontal jitter excitation or localized nonlinear/optics perturbations breaking $\varepsilon_D$ invariance
    & BTe 2026-06-24 16:00 near BT2; Fig.~\ref{fig:epsilon_D:bte:x}, Table~\ref{tab:emittance}(b) \\
    Small vertical $\gamma\mathcal{H}_{\Delta\eta,y}\sigma_{\delta_{\mathrm{b}}}^2$ over most of the line despite persistent $\gamma\varepsilon_y$ growth (even at low $\|\rho_{xy}\|_{\mathrm{F}}$)
    & Hidden residual lattice dispersion ($\eta_{\mathrm{lat},y} \simeq -\eta_{\mathrm{eff},y}$ or BPM cross-plane leakage cancellation in Eq.~\eqref{eq:bpm_imbalance}), or intra-bunch non-dispersive growth
    & BTe 2026-01-25, June 2026; Figs.~\ref{fig:eta:bte:y}, \ref{fig:rho:bte}, Table~\ref{tab:emittance}(b) \\[0.5em]
    Large horizontal $\gamma\varepsilon_x$ growth without a pronounced downstream rise in $\gamma\varepsilon_{D,x}$ (nor a correspondingly distinctive $\gamma\mathcal{H}_{\Delta\eta,x}\sigma_{\delta_{\mathrm{b}}}^2$ signature)
    & Intra-bunch second-moment processes invisible to BPM centroid covariances (e.g., ISR/CSR~\cite{Funakoshi_2024}, chromatic/optics mismatch) and/or hidden residual horizontal dispersion
    & BTp 2026-06-11, BTe 2026-03-17; Figs.~\ref{fig:epsilon_D:btp:x}, \ref{fig:epsilon_D:bte:x}, Table~\ref{tab:emittance} \\
    \hline\hline
  \end{tabular*}
\end{table*}

\section{Conclusion}
\label{sec:conclusion}

We have reexamined the interpretation of dispersion measurements for emittance preservation in beam transport lines, motivated by the long-standing emittance blowup observed in the SuperKEKB beam transport lines.
From the covariance structure of shot-to-shot orbit, trajectory-angle, and centroid-energy jitter, the measured dispersion decomposes into static lattice dispersion and a beam-state-dependent effective dispersion,
$\eta_{\mathrm{meas}} = \eta_{\mathrm{lat}} + \eta_{\mathrm{eff}}$.
Because routine dispersion correction targets $\eta_{\mathrm{meas}}$ rather than $\eta_{\mathrm{lat}}$ directly, minimizing $\eta_{\mathrm{meas}}$ can leave a finite residual lattice dispersion
that degrades the downstream projected emittance equally in multi-wire and Q-scan measurements.

To diagnose beam-state evolution independently of this ambiguity, we introduced the extended emittance
$\varepsilon_D = \sqrt{\det\lr{\Sigma_D}}$---which is invariant under linear dispersion mixing and uncoupled linear transport---and
evaluated it alongside the $\eta_{\mathrm{meas}}$-based dispersion indicator $\gamma\mathcal{H}_{\Delta\eta}\sigma_{\delta_{\mathrm{b}}}^2$
and the transverse correlation norm $\|\rho_{xy}\|_{\mathrm{F}}$ using archived SuperKEKB BTp and BTe data.
The observations confirm that substantial vertical emittance growth can persist even when the measured vertical dispersion indicator remains small,
whereas excessive downstream vertical blowup tracks $\|\rho_{xy}\|_{\mathrm{F}}$ in Arc-2,3
and variations in $\gamma\varepsilon_{D,x}$ on 2026-06-24 expose non-dispersive jitter evolution.
Together, these complementary observables provide a self-consistent basis for guiding future beam-based optics tuning, targeted BPM readout balance checks,
and systematic emittance-preservation studies in high-luminosity collider injection lines and linac-based facilities.

\begin{acknowledgments}
  The author would like to thank all members of the SuperKEKB project for providing the opportunity to carry out this study.
  The author also acknowledges the continuous efforts of the injector, beam transport,
  and diagnostics groups in operating the accelerator and maintaining the measurement systems that made these observations possible.
\end{acknowledgments}

\bibliographystyle{apsrev4-2}
\bibliography{references}

\end{document}